\documentclass[runningheads]{llncs}
\usepackage[T1]{fontenc}

\usepackage{newtxtext}       %
\usepackage[varvw]{newtxmath}       
\usepackage{hyperref}
\usepackage{tikz}
\usepackage{enumitem}
\usepackage{xcolor}
\usetikzlibrary{positioning, arrows.meta, shapes.geometric, fit}
\usepackage{graphicx}
\usepackage{booktabs}
\usepackage{tcolorbox}
\usepackage{amsmath}
\usepackage{pifont}
\usepackage{todonotes}
\usepackage{subcaption}
\usepackage{tabularx}
\usepackage{multirow}
\usepackage{orcidlink}

\usepackage{color}

\begin{document}
\title{SnapIR: Capturing Web Search Over Time}
%
%
\author{J\"{u}ri Keller\inst{1} \orcidlink{0000-0002-9392-8646} \and
	Alisa Rieger\inst{2}
	\orcidlink{0000-0002-2274-1606} \and
	Timo Breuer\inst{1} \orcidlink{0000-0002-1765-2449} \and
	Philipp Schaer\inst{1} \orcidlink{0000-0002-8817-4632}
}
\institute{
	TH Köln - University of Applied Sciences, Cologne, Germany
	\and
	GESIS-Leibniz Institute for the Social Sciences, Cologne, Germany
}

\authorrunning{Keller et al.}

\maketitle              
\begin{abstract}
	Studying web search requires datasets that connect information needs, queries, search results, retrieved content, and relevance assessments. Longitudinal evaluations additionally require repeated observations to capture changes over time. Few datasets cover all these components, and redistribution is often constrained, which makes reuse difficult.
	We propose SnapIR, an open-source toolkit for collecting and assessing web search snapshots for single-snapshot and longitudinal studies. SnapIR covers the full pipeline from acquiring information needs, over topic and query generation, gathering search engine result pages and web page snapshots, up to relevance assessments through humans or Large Language Models (LLMs).
	We demonstrate its use through a longitudinal analysis covering 30 topics over three weeks, examining differences in search outputs between static topics and dynamic topics related to ongoing news events. The results indicate substantial differences in SERP components over time and across topic types.
	SnapIR substantially simplifies the creation of dynamic datasets and thereby supports empirical research on web search.

\end{abstract}

\section{Introduction}\label{sec:introduction}
The web is a fundamental pillar of modern information infrastructure, and web search shapes what information people encounter~\cite{DigitalNewsReport2026,ekstrand2022fairness}. Web search changes over time as search engines evolve: new features are introduced that change how and what results are presented and how web pages are ranked on search engine results pages (SERPs)~\cite{oliveira_evolution_2023}. Meanwhile, users’ information needs evolve~\cite{DBLP:conf/sigir/TakedaSMI17}, and changes in topics and available content can alter which information satisfies those needs.

Research that considers the temporal dynamics of web search covers a broad range of topics, including political bias in search results during elections~\cite{damiao_evidence_2026,metaxa_search_2019}, the effects of Large Language Models (LLM) based features such as AI overviews on web traffic~\cite{khosravi_impact_2026,agarwal_impact_2026,chapekis_investigating_2026}, system output for news-related queries~\cite{trielli_search_2019a,ulloa_novelty_2024}, and how the effectiveness of retrieval systems changes over time~\cite{DBLP:conf/ecir/BevendorffWPS24,DBLP:conf/acl/KirstenPWUGZ26}.
Recent work on dynamic evaluation environments~\cite{DBLP:conf/sigir/Soboroff06,DBLP:conf/clef/SaezMG21,DBLP:conf/ictir/KellerBS24} and longitudinal evaluation initiatives such as LongEval~\cite{DBLP:conf/sigir/GaluscakovaDSMG23,DBLP:conf/clef/BouarabaBCEFGGI26} further highlight the growing attention to the temporal dimension of web search.
Longitudinal research of this kind requires access to web search data, captured at multiple points in time and linked across collection dates.




Most widely used search engines are privately owned, providing limited transparency and access to data for research.
Although the widely recognized need for such data for research purposes has prompted certain legal exemptions and the establishment of official pathways for researchers to access it, we have not yet reached a stage of straightforward access or legal clarity~\cite{brown_web_2025,selling_data_2025,blog_enforcing_2026,DSA_2022}.
As of now, many researchers in this space still operate in gray areas where it is unclear what data can be shared without risking infringement of copyright, terms of service, or privacy rights.
Unlike crawls of a single platform, scraping SERPs and their corresponding source websites involves multiple data providers, each with its own terms of service and regulations, and varying amounts of person-related material, which can complicate data sharing due to copyright or data-protection laws.
These uncertainties discourage researchers who collect web search data from publicly sharing it, so that other researchers cannot use it to advance this research.
Yet, current societal debates on the impact and regulation of large online platforms and search engines underscore that advancing research in this area is a priority that should not be delayed~\cite{rankin_eu_2026,savage_ai_2025}.
Consequently, research toolkits that support independent data collection are needed.


In this resource paper, we introduce \texttt{SnapIR}, a novel toolkit for capturing and assessing web search data that supports single-snapshot and longitudinal studies. \texttt{SnapIR} connects information needs, SERPs, retrieved web pages, and relevance assessments across collection dates in a coherent, automatable pipeline. We make two contributions: (1) \texttt{SnapIR}: A software toolkit released under the MIT licence with tutorials, examples and an agent skill,\footnote{GitHub: \url{https://github.com/irgroup/snapir} Pypi: \url{https://pypi.org/project/snapir/}}
and (2) a longitudinal analysis, demonstrating its use by analyzing a dataset covering 30 topics over three weeks, examining differences in search outputs between established TREC topics and newly created dynamic topics related to current news. We release the topics, queries, rankings, and the subset of extracted document texts available under Creative Commons licenses.\footnote{The openly licensed sample dataset will be made publicly available in the camera ready version.} 
%

\section{Related Work}\label{sec:related-work}

\subsubsection{Dynamics of Web Content and Search.}
A growing body of work shows how rapidly web content and search results change, and why single-snapshot measurements risk misrepresenting them.
For instance, in 2000 Cho and Garcia-Molina~\cite{cho_evolution_2000} tracked 720,000 web pages daily over the course of four months, finding that it takes ``about 50 days for 50\% of the web to change or to be replaced by new pages''.
Conducting hourly and sub-hourly crawls of frequently visited webpages for a more fine-grained analysis in 2007, Adar et al.~\cite{adar_web_2009a} found that large proportions change with a sub-hourly frequency, identifying dynamic page content that changes and stable page content that remains the same.
More recently, Bevendorff et al.~\cite{DBLP:conf/ecir/BevendorffWPS24} tracked search results for product review queries across three major search engines over one year, finding that result quality declines as search engines struggle to filter out mass-produced, search-engine-optimized content, while algorithmic updates lead only to short-time improvements.
Investigating novelty in search results on news topics during the 2020 US election, Ulloa et al.~\cite{ulloa_novelty_2024} found that the rate at which new information enters search results varies by topic type, region, and candidate.
Together, these studies highlight that temporal tracking is essential for understanding what search engines show to users.

\subsubsection{Dynamic Test Collections and Evaluation.}
The evaluation of most current IR systems relies on static test collections, including BEIR~\cite{thakurBEIRHeterogeneousBenchmark2021} and the TREC Deep Learning tracks~\cite{DBLP:journals/corr/abs-2003-07820}. These benchmarks rely on frozen corpus, queries and information needs. In contrast, dynamic test collections additionally capture changes in one or many components~\cite{DBLP:conf/sigir/Soboroff06,DBLP:conf/ictir/KellerBS24}. Few test collections contain temporal snapshots and in time relevance judgments, such as TREC-Covid~\cite{DBLP:journals/sigir/VoorheesABDHLRS20}, that covers a highly specialized, medical search during a pandemic. The LongEval datasets cover web~\cite{DBLP:conf/sigir/GaluscakovaDSMG23,DBLP:conf/clef/AlkhalifaBDEAFG24} and scientific~\cite{DBLP:conf/clef/CancellieriEFFGSGIKKMPP25,DBLP:conf/clef/BouarabaBCEFGGIKKKMPPSS26} search but rely on pseudo relevance labels based on clicks. Further, test collections focus on temporal queries that contain for example dates or events~\cite{DBLP:conf/www/JohoJB14,DBLP:conf/ntcir/JohoJBYY16}.
The archive query log (AQL)~\cite{DBLP:conf/sigir/ReimerSFGS0HP23,DBLP:conf/ecir/MerkerRSP26} contains more than 25 years of queries and SERPs, gathered from the internet archive. AQL-25 comprises 553 million SERPs from 775 search providers across six web archives. These resources support retrospective analyses, the coverage of which depends on available archival captures. \texttt{SnapIR} complements this approach through prospective, repeated collection for predefined topics, enabling in time assessments.

\subsubsection{Tooling for Search Data Collection and Assessment.}

The Result Assessment Tool (RAT) supports studies of search results by integrating result scraping and human assessment~\cite{DBLP:conf/chiir/SunklerBKKSL26,DBLP:conf/isiwi/SchultheissSYSML23}. While RAT provides interfaces for gathering and assessing search results, \texttt{SnapIR} emphasizes configurable, automated longitudinal collection, linking repeated observations to document versions and relevance assessments.
Other toolkits primarily address individual stages of collection construction. Heritrix\footnote{\url{https://github.com/internetarchive/heritrix3}}, developed by the Internet Archive\footnote{\url{https://archive.org/}}, supports web crawling and archiving. Annotation tools include systems designed for relevance assessment in IR experiments, such as DocTAG~\cite{DBLP:conf/ecir/GiachelleIS22}, Doctron~\cite{DBLP:conf/sigir/Irrera0SS25}, and Relevation!~\cite{DBLP:conf/sigir/KoopmanZ14a}, as well as general-purpose tools such as Doccano~\cite{doccano}. LLM-generated relevance judgments are another emerging direction, although their reliability remains debated~\cite{DBLP:conf/sigir/ArabzadehC25a,DBLP:journals/corr/abs-2409-15133,10.1145/3624730}. Prompts such as \texttt{-DNA-}~\cite{DBLP:conf/sigir/0001SC024} and toolkits like UMBRELA~\cite{DBLP:journals/corr/abs-2406-06519} provide reusable approaches to automated assessment.
\texttt{SnapIR} integrates these stages into a configurable and automatable workflow for capturing web search over time. It links topics and queries to repeated SERP observations, archived page content, and human or automated relevance assessments, and exports the resulting snapshots for IR experiments. 

\section{SnapIR Toolkit}\label{sec:methodology}
\begin{figure}[t]
	\includegraphics[width=\textwidth]{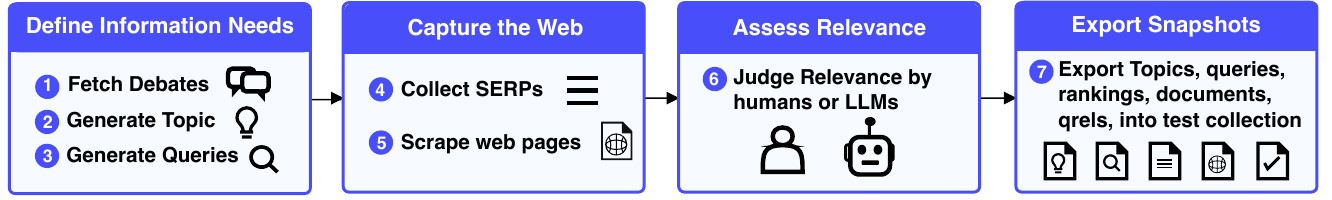}
	\caption{Overview of the main steps in the dataset acquisition pipeline.} \label{fig:pipeline}
\end{figure}

\texttt{SnapIR} enables to capture snapshots of live search scenarios including recent information needs, dynamic topics and queries, SERPs with ranked web pages and in time assessed relevance labels. In this section we go over the steps supported by the toolkit and required to create a dynamic dataset. Figure~\ref{fig:pipeline}, illustrates the whole pipeline with seven sequential steps.

\subsection{Fetch Debates}
Foundational to every retrieval test collection are the information needs. They define on what domains and specific topics the search systems will be tested. For this example, we rely on the news domain as, it is an established domain in IR research and is notoriously dynamic with potentially many changes throughout the captured time frames. However, any other source of information needs, or topics, can be used.
Real-world information needs are acquired in the form of debates provided by euro|topics.\footnote{\url{https://www.eurotopics.net}} These debates describe recent news events through various press articles and a short introductory summary. euro|topics aims at building bridges between viewpoints by examining news from different perspectives. Therefore, they monitor over 500 media outlets and summarize them in so called debates which are released every workday in five languages~\cite{_european_2026}. We capture the debates, including the referenced articles as a representation of real world information needs, curated by journalists.

\subsection{Generate Topics}
Traditionally, information needs are formalized into structured representations called topics to preserve the necessary details for the retrieval and the assessment process~\cite{10.5555/1121636}. While different topic structures are used for different use cases~\cite{10.5555/1121636,DBLP:conf/ecir/LykkeLLI10,DBLP:conf/trec/Collins-Thompson14}, topics comprising a title, description, and a narrative have largely become established~\cite{10.5555/1121636,DBLP:journals/ftir/Sanderson10}.
We synthetically formalize the information needs into topics by prompting an LLM with a debate and the task to generate a structured retrieval topic~\cite{DBLP:conf/sigir/KellerFEHBLS26}.\footnote{All prompts and the generated and edited topics are available on GitHub: \url{https://github.com/irgroup/snapir/tree/main/examples/dynamic-dataset/data}}

\subsection{Generate Queries}
Subsequently, search queries are generated based on the topic and the debate.
This step broadens the variety of aspects of a topic to retrieve more diverse documents. It also aligns queries with modern search behavior, where queries are often more expressive and formulated in natural language rather than short, keyword-style topic titles.
The queries are generated from the debate, the topic title and the description. We exclude the narrative from query generation and use it only to guide relevance assessment later, following its role in TREC topics as a specification of what makes a document relevant~\cite{DBLP:conf/trec/Voorhees03}.

\subsection{Collect SERPs}
In the next step, the SERPs are acquired, relying on SerpApi,\footnote{\url{https://www.serpapi.com}} a service that provides an API for various search engines.
For the example dataset, we focused on the first Google search results page, which is queried on a daily basis from the UK. However, different settings like other search engines, locations, languages, ranking depths or intervals can be easily configured.
Besides the organic search results, all other SERP components are captured, including the AI overviews (AIOs), news banner, related searches, and many more. This allows tracking how the SERP evolves over time.

\subsection{Scrape Web Pages}
After retrieving the SERPs, the referenced web pages are scraped. This includes not only the organic results but also the references in the AIOs, top stories, and many more.
For temporal data collection, the toolkit provides an option to scrape not only the currently ranked web pages, but also the previously ranked ones, to capture the evolution of the content.
This scraping process can be done fully automatically or manually assisted, depending on the required data quality and the web pages. Further tooling is provided to assess and clean the scraped pages or manually scrape only the pages with detected errors.
The results are saved as mHTML web archives, screenshots, and body text.

\subsection{Assess Relevance}
Two methods of relevance assessment are directly supported: Human relevance assessments through SoSci\footnote{\url{https://www.soscisurvey.de/en/index}} questionnaires and synthetic relevance assessments using LLMs.
SoSci provides a scriptable questionnaire solution supporting sophisticated online questionnaires that can be directly integrated into crowdsourcing platforms such as Prolific.\footnote{\url{https://www.prolific.com}}
SnapIR provides the tooling to automatically create questionnaires based on a template for one or more queries. By default, this includes the topical relevance of web pages (judged as not relevant, relevant, or highly relevant), the relevance of the AIO, and a free-text feedback form. The questionnaire also includes an initial training section with interactive examples on the relevance labels and two attention checks that sample previous web pages but require checking a specific answer. However, the study content is fully configurable using a different template than the one we used for this dataset.
Additionally, synthetic relevance judgments can be created directly based on the extracted web page texts by providing an OpenAI-like API endpoint. By default, the \texttt{-DNA-} prompt, which utilizes the full topic as reference, is used~\cite{DBLP:conf/sigir/0001SC024}. 

\subsection{Export Snapshot}
The acquired dataset can be exported as self contained snapshots, including documents, queries and topics, rankings and qrels. Standard TREC formats are used for the exports and the snapshots are packaged so that they are readable by \texttt{ir\_datasets\_longeval}~\cite{DBLP:conf/clef/KellerFHAPS25} to provide a standardized and established interface for IR experiments~\cite{DBLP:conf/sigir/MacAvaneyYFDCG21}. The interface provides two timelines: one that follows the natural flow of time, such as days or months, and one that provides snapshots relative to the query emergence date. When topics are added to the dataset on different dates, the date relative timeline allows analysis of the topics in natural, sequential order. In contrast, the emergence relative timeline can be used to compare the progression of topics simultaneously.

\texttt{SnapIR} provides Python bindings and a simple CLI for execution. Furthermore, a Docker Compose stack containing an automated data pipeline based on the open-source orchestration engine Prefect\footnote{\url{https://www.prefect.io/}} is provided. With it, the data collection process can be fully automated. Finally, we provide an agent skill that provides task specific guidance for selecting, combining, and interpreting the toolkit's capabilities. This lets coding agents run, resume, and diagnose collection builds on a researcher's behalf.

\section{Analyzing Web Search Over Time}\label{sec:results}

To showcase the capabilities of the toolkit we created and analyzed a large dataset spanning almost two months of data, from July 28 until September 15, 2026. The pipeline was run on a daily basis, collecting daily snapshots. In total, we gathered 2.6 TB of data, comprising 742 thousand document snapshots and 10.6 thousand SERPs.

\subsection{Method}
%
For the dynamic topics, we generated\footnote{The LLM \texttt{Qwen3.5-122B-A10B} was used to generate all topics  and queries.} over 150 candidate topics and discussed them with at least two authors. The topics were sometimes slightly edited and eventually selected for inclusion. Because we focused on temporal progression, the inclusion criteria emphasized the topic's recency, potential dynamic progression, and general interest indicated by multiple, internationally referenced news articles. Estimating progression is challenging, so we relied on the best of our knowledge~\cite{kulkarni_understanding_2011}. In total, we selected 20 dynamic topics and added 10 static topics from the established TREC 2018 Common Core test collection as a contrast~\cite{DBLP:conf/trec/SoboroffHH18}. The static topics were also manually filtered, and topics that appeared to be stable and not too US-centric were selected. For each topic, 5 queries were generated\footnote{Prompt: \url{https://github.com/irgroup/snapir/blob/main/examples/dynamic-dataset/data/queries-static.yaml}}, yielding a total of 100 dynamic and 50 static queries. For the SERPs, we relied solely on Google Search for this example and considered only the first results page. However, different search engines and settings are likewise possible. Since the dynamic topics emerged on different days, we relied on the snapshot timelines, placing snapshots in relation to the emergence dates. The static topics were tracked since the first dynamic topic emerged. For the analysis, we limit ourselves to the first three weeks after topic emergence. In total, 3214 SERPs were considered, and 86 were missing due to technical difficulties.
%
We use the following measures, with snapshot 0 as the reference unless stated otherwise.
\begin{itemize}
	\item \textbf{Component prevalence}: proportion of successfully retrieved SERPs containing a component, such as an AIO, Top Story or other.
	\item \textbf{Source--ranking overlap}: Jaccard similarity between AIO source URLs and organic result URLs for the same query and snapshot.
	\item \textbf{Source stability}: Jaccard similarity of AIO source sets against each query's first observed AIO or snapshot $t-1$, computed for URLs and domains. Self-comparisons are excluded, and both observations must have successfully extracted, non-empty source sets.
	\item \textbf{Creation and deletion rates}: numbers of added and removed organic result URLs, respectively, each divided by the number of URLs in the reference ranking.
	\item \textbf{Text change}: proportion of URLs present in both rankings whose extracted text differs.
	\item \textbf{Ranking similarity}: Rank-Biased Overlap (RBO)~\cite{DBLP:journals/tois/WebberMZ10} between organic URL rankings, with $p=0.8$.
	\item \textbf{Domain stability}: Jaccard similarity of organic result domain sets at snapshot $t$ against snapshot 0 or $t-1$. Both SERPs must be successfully retrieved.
	\item \textbf{Concept Shift}: Prevalence of concepts, extracted from web pages with Lloom~\cite{DBLP:conf/chi/ParadisUC26}, across snapshots.
\end{itemize}

\subsection{Results}

\subsubsection{Topical Scope.}
The 20 dynamic topics are derived from euro|topics debates that contain editorial keywords that we pass on to the dynamic topics (69 distinct tags, 8.1 per debate). Since the 10 static topics from TREC Core 2018 do not contain such metadata, we automatically annotated them with the same vocabulary by prompting Claude Opus 5 (24 distinct tags, 4.0 per topic). The resulting vocabularies overlap only weakly, sharing 15 of 78 keywords. Dynamic topics are dominated by geopolitical and conflict-related categories: International Relations (65\% of debates), Crises / War (60\%), U.S. (50\%), Military (40\%), Russia (35\%), and Ukraine (25\%), and are consistently localized: every dynamic debate carries at least one country or region tag. The static topics instead concentrate on thematic, largely apolitical domains: Science / Research (60\% of topics), Health and Medicine (40\%), Society (30\%), and Domestic Policy (30\%). Three rather generic keywords are prominent in both sets: Global (30\% vs. 40\%), Society (20\% vs. 30\%) and Domestic Policy (15\% vs. 30\%). Because the dynamic tags are editorial while the static ones were automatically assigned, and because the two sets differ in tag density, these proportions should be read as indicative rather than exact. However, the direction of the difference is nevertheless unambiguous, in that the emerging topic set is event-driven and concentrated on an ongoing conflict cycle, while the static test collection represents stable, recurring information needs.

\subsubsection{SERP Components.}

\begin{figure}[t]
	\centering
	\includegraphics[width=.8\textwidth]{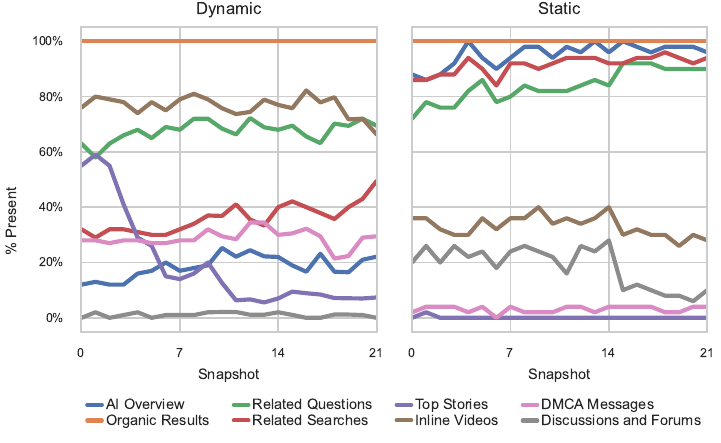}
	\caption{Prevalence of SERP components across snapshots and topic types.} \label{fig:serps-snapshots}
\end{figure}

We examine how the SERPs of dynamic and static topics differ and evolve over time. Figure~\ref{fig:serps-snapshots} shows the component prevalence across snapshots.
\textbf{SERP composition differs between the two topic types.} Dynamic-topic SERPs more frequently contain \textit{Top Stories}, \textit{Inline Videos}, and \textit{Digital Millennium Copyright Act (DMCA) Messages}, whereas static-topic SERPs more frequently contain \textit{AIOs}, \textit{Related Searches}, and \textit{Discussion and Forum} components.
DMCA messages appear in 28.8\% of dynamic-topic SERPs, compared with 3.1\% of static-topic SERPs.
\textbf{AIOs are substantially more frequent for static topics}, appearing in 95.3\% of static-topic SERPs, compared with 18.4\% of dynamic-topic SERPs. For dynamic topics, their prevalence increases from 12.0\% at snapshot 0 to over 20\% at snapshot 10, and fluctuates thereafter. For static topics, prevalence also fluctuates but remains
above 85\%.
Component prevalence fluctuates, and \textbf{some SERP components show a clear prevalence trend over time}. Top Stories indicate the strongest trend, declining for dynamic topics: their prevalence starts at 55.0\% at snapshot 0, initially increases, and then falls below 10\% at snapshot 11, reaching 7.4\% at snapshot 21. Across the three weeks, Top Stories appear in 19.7\% of dynamic-topic SERPs, compared with 0.1\% of static-topic SERPs.

\subsubsection{AI Overviews.}

\begin{table}[t]
	\centering
	\caption{Summarization statistics of AIOs.}
	\label{tab:serp-components}
	\setlength{\tabcolsep}{6pt}
	\resizebox{\textwidth}{!}{%
		\begin{tabular}{lcccccc}
			\toprule
			        & \textbf{Queries} & \textbf{SERPs} & \textbf{AIOs}              & \textbf{\shortstack{First AIO \\median (std.)}} & \textbf{\shortstack{Mean \\Sources}} & \textbf{\shortstack{Source–ranking \\overlap}} \\
			\midrule
			Static  & \phantom{0}50    & 1,100          & 1,048 (95.3\%)             & 0  (0.3)                                        & 10.13                                & 0.23                                           \\
			Dynamic & 100              & 2,114          & \phantom{0,}390   (18.4\%) & 4 (5.6)                                         & \phantom{0}7.48                      & 0.16                                           \\
			\bottomrule
		\end{tabular}
	}
\end{table}

Next we investigate when AIOs appear first and how the URLs provided with them overlap with the organic ranking URLs across snapshots. Table~\ref{tab:serp-components} present the summarization statistics, comparing both topic types.
AIOs are in 95.3\% of the static-query SERPs but \textbf{only 18.4\% of the dynamic-query SERPs contain AIOs}. All 50 static queries receive an AIO at least once, compared with 35 of the 100 dynamic queries. Among queries with at least one detected overview, static-query SERPs show an AI overview
with the median appearance of day 0 while \textbf{dynamic-query SERPs show an AIO after 4 days}, with much more variance. For static queries, the latest recorded appearances was on the first two snapshots, whereas for dynamic queries it was at snapshot 18.

AIO source extraction was incomplete for some detected AIOs due to provider issues. Of the 390 dynamic-topic overviews 18.2\% sources could not be extracted and 8.2\% of the 1,048 static-topic overviews. Missing sources do not indicate that the overview displayed no citations. The analysis of sources is therefore restricted to observations with successfully extracted sources.
Among overviews with successfully extracted sources, dynamic topics have an average of 7.48 distinct sources, compared with 10.13 for static topics. \textbf{The mean source-ranking overlap is generally low} at 0.162 for dynamic topics and 0.232 for static topics.
With the AIO source data we collected, we could compare the stability of sources over time for 20 dynamic-topic AIOs and 50 static. Sources show a lower mean source stability for dynamic topics than for static topics. \textbf{The mean source stability fluctuates over time} but without clear trends. Relative to the immediately preceding snapshot, mean URL similarity is 0.280 for dynamic topics and 0.380 for static topics. Similarity to the first AIOs is lower, at 0.112 and 0.264, respectively.
Domain-level similarity is higher than URL-level similarity for both topic types. Against the preceding snapshot, mean domain similarity is 0.420 for dynamic topics and 0.467 for static topics. Against snapshot 0, the corresponding values are 0.271 and 0.370.

\subsubsection{Organic Results.}

\begin{figure}[t]
	\centering
	\begin{minipage}[t]{.48\textwidth}
		\centering
		\includegraphics[width=\textwidth]{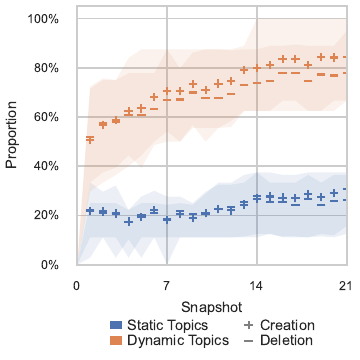}
		\caption{Creation and deletion rates by topic type and snapshot.} \label{fig:change-rates}
	\end{minipage}\hfill
	\begin{minipage}[t]{.49\textwidth}
		\centering
		\includegraphics[width=\linewidth]{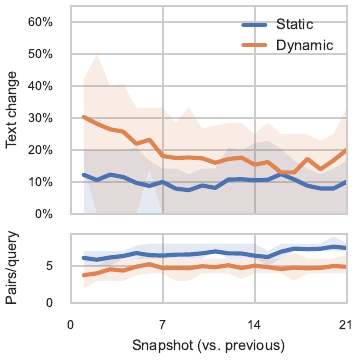}
		\caption{Text change compared to the previous day.}
		\label{fig:text-change}
	\end{minipage}
\end{figure}

We also observed changes in the ranking of organic results and compared the set of documents, their ranking, and the represented domains.
%
Figure~\ref{fig:change-rates} shows the creation and deletion change rates over time. \textbf{Dynamic-topic rankings have higher creation and deletion rates} compared to static-topic rankings. At snapshot 1, mean creation and deletion rates are 50.6\% and 51.7\%, respectively, for dynamic topics, compared with 21.8\% and 22.1\% for static topics. By snapshot 21, these values reach 84.4\% and 77.8\% for dynamic topics, compared with 30.8\% and 26.4\% for static topics. Both measures do not always align because documents are not necessarily replaced directly but substituted with different SERP components.

On average, 6.7 and 4.7 documents per query remain in the ranking one day later and have usable captures at both dates for static and dynamic topics, respectively. The mean per-query text-change rates among these documents are 10\% and 19.5\%, respectively (Figure~\ref{fig:text-change}). For \textbf{dynamic topics, the text-change rate decreases} from 30.4\% to 18.2\% after one week and then fluctuates between 13\% and 20\%, for static topics, it stays fairly consistently around 10\%. For the static topics, consistently more documents are kept between days.

\begin{figure}[t]
	\centering
	\includegraphics[width=\textwidth]{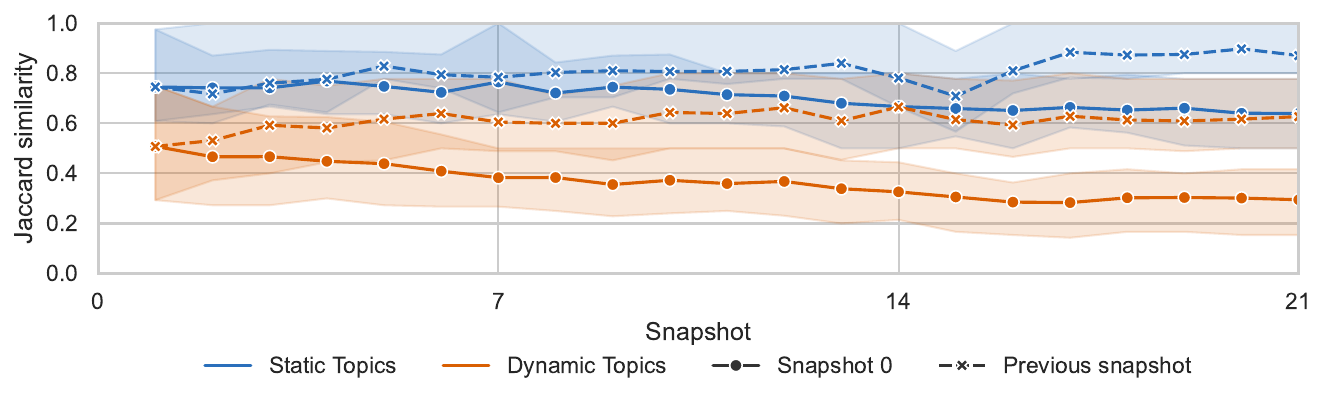}
	\caption{Domain stability of the ranked web sites compared to the first and the previous snapshot across static and dynamic topics.} \label{fig:domain-stability}
\end{figure}

The ranking similarity is much higher for static topics compared to dynamic topics. It decreases from 0.423 at snapshot 1 to 0.201 at snapshot 21 for dynamic topics. \textbf{Static-topic rankings retain higher similarity}, with mean RBO of 0.801 and 0.751 at the same snapshots.
%
We also compare the stability of domains over time to the first and the previous snapshot.
Results indicate that the set of domains is more similar for the static topics and compared to the previous snapshot (Figure~\ref{fig:domain-stability}). For dynamic topics, mean domain similarity to snapshot 0 decreases from 0.508 to 0.295. Similarity between consecutive snapshots initially increases and subsequently fluctuates around 0.60--0.66. For static topics, similarity to snapshot 0 remains relatively stable during the first week before declining to 0.640. In contrast, consecutive-snapshot similarity generally increases, reaching 0.871.

\subsubsection{Example.}

\begin{figure}[t]
	\definecolor{query1}{HTML}{1F77B4}
\definecolor{query2}{HTML}{FF7F0E}
\definecolor{query3}{HTML}{2CA02C}
\definecolor{query4}{HTML}{D62728}
\definecolor{query5}{HTML}{9467BD}

\newcommand{\querycircle}[1]{%
  \tikz[baseline=-0.5ex]{
    \node[circle, fill=query#1, text=white,
          inner sep=0pt, minimum size=1.2em,
          font=\scriptsize\bfseries] (number) {#1};
  }%
}

	\centering
\begin{tcolorbox}[
    colback=gray!5!white,
    colframe=gray!40!black,
    boxrule=0.5pt,
    arc=2pt,
    left=4pt,right=4pt,top=0pt,bottom=0pt,
    width=\textwidth,
    fontupper=\scriptsize
]
\begin{tabularx}{\linewidth}{
    @{} p{0.45\linewidth}
    @{\hspace{1em}}|@{\hspace{1em}} X @{}
}
    \vspace{0pt}
    \textbf{Title:}
    
    FIFA World Cup Stake Sale
    \par\vspace{0.3em}

    \textbf{Description:} 
    
    What are the latest developments, financial details,
    and stakeholder reactions regarding FIFA's proposal
    to sell World Cup stakes?
    \par\vspace{0.3em}

    \textbf{Narrative:}
    
    Relevant documents must report on the specific proposal
    to sell up to 20\% of FIFA's World Cup stake to private
    investors, including updates on the plan's current status,
    UEFA's opposition, or member association voting outcomes.
    Content must be directly related to the recent debate.
    Not relevant are general FIFA corruption scandals,
    unrelated sponsorship agreements, or historical analyses
    of football commercialization that do not address this
    specific ongoing controversy.
    \par\vspace{0.8em}

    \textbf{Queries:}
    \begin{enumerate}[
        label=\protect\querycircle{\arabic*},
        leftmargin=2em,
        labelsep=0.5em,
        itemsep=2pt,
        topsep=3pt,
        parsep=0pt
    ]
        \item FIFA World Cup stake sale latest updates
        \item FIFA member associations 20 million vote stake sale
        \item UEFA reaction FIFA World Cup stake sale
        \item FIFA selling 20 percent World Cup stake details
        \item Infantino Trump World Cup stake deal rumors
    \end{enumerate}

    &
    \vspace{0pt}
    \begin{minipage}[t]{\linewidth}
        \centering
        \includegraphics[width=\linewidth]{
            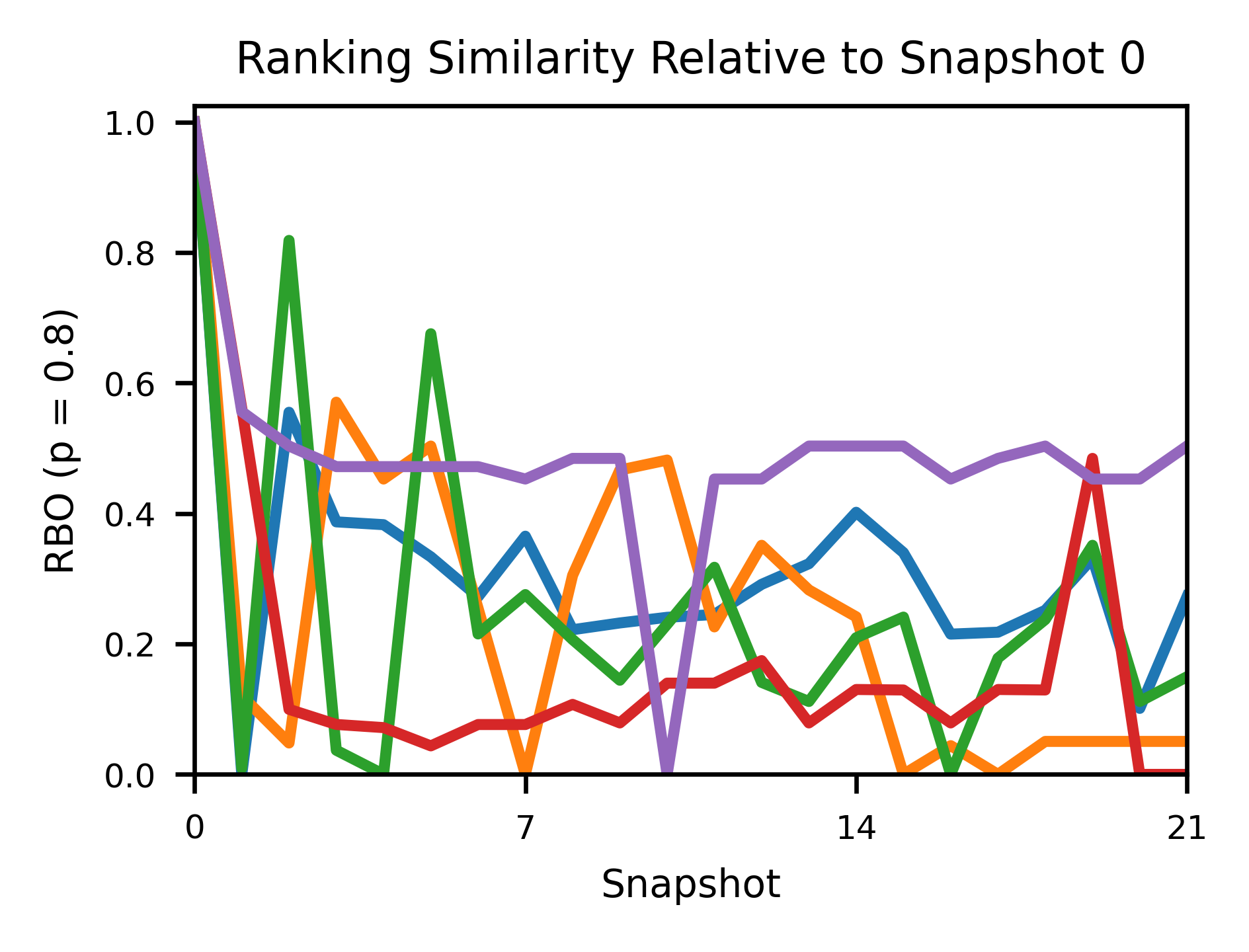
        }

    \end{minipage}

    \par\vspace{0.8em}

    \begin{minipage}[t]{\linewidth}
        \centering
        \scriptsize
        SERP components across the five queries.
        \par\vspace{0.6em}

        \setlength{\tabcolsep}{3pt}
        \renewcommand{\arraystretch}{1.1}
        \begin{tabular}{@{}lcccc@{}}
            \toprule
            & \textbf{30 Jul.} & \textbf{6 Aug.} & \textbf{13 Aug.} & \textbf{20 Aug.}\\
            \midrule
            Snapshot          & 0   & 7 & 14 & 21 \\
            Organic results   & 7.4 & 7.6 & 8.4 & 8.4\\
            Top Stories       & 5/5 & 0/5 & 0/5 & 0/5 \\
            Related questions & 4/5 & 3/5 & 4/5 & 4/5 \\
            Short videos     & 2/5 & 3/5 & 1/5 & 0/5 \\
            AI overview       & 0/5 & 0/5 & 1/5 & 1/5\\
            \bottomrule
        \end{tabular}
    \end{minipage}
    \\
\end{tabularx}

\par\vspace{0.6em}
\end{tcolorbox}
	\vspace{-3em} 
	\caption{Summarizing example for the Topic ``FIFA World Cup Stake Sale.''}
	\label{fig:example_box}
\end{figure}

In a case study we specifically analyze the topic entitled Fédération Internationale de Football Association (FIFA) World Cup Stake Sale~\cite{GianniInfantinosPlan}. Figure~\ref{fig:example_box} displays the topic, queries and summarization statistics including the ranking similarity. The topic asks for the latest developments with regards to the FIFA proposal to sell stakes in the commercial rights of the World Cup tournaments to private investors. The created queries focus on different aspects such as latest updates, reaction of the Union of European Football (UEFA), further details and rumors. On July 28, 2026, The Times initially reported about the rumors, leading to international criticism over the next days. Two days later, on July 30, euro|topics released a debate~\cite{eurotopics_worldcupstakes_2026} and we included the topic in the collection. On the next day, July 31. the FIFA president released a statement in which he abandoned the plans~\cite{cnn_fifascrapsplans_2026}. On August 6th, the FIFA held a crisis meeting and attempted to present a united front to move past the conflict.

The SERPs reflect this unfolding controversy. Top Stories appear for all five queries in the first three snapshots, and only rarely thereafter. The mean number of organic results increases from 7.4 at snapshot~0 to 8.4 at snapshot~21. An AI overview first appears for query~4 at snapshot~10 and persists through snapshot~17 while the other queries do not show any.
The rankings fluctuate considerably: query~5 has the highest mean similarity to the initial ranking, while query~4 has the lowest, despite a temporary recovery at snapshot~19.

Web pages also continue to change after the proposal's withdrawal. At snapshots~7,~14, and~21, respectively, 25\%, 26\%, and 38\% of eligible query-article pairs show text changes relative to the preceding day.
Nevertheless, the general concepts remain prevalent over time. More specific concepts reveal shifts in emphasis: discussion of member-association incentives decreases from 52\% to 35\%, while stakeholder rejection increases from 59\% to 83\%.
The example shows a high per query variance for the same topic and across time. While the ranking and texts continue to change, the thematic concepts remain mostly present.

\section{Discussion and Limitations}
The results show that users are presented with vastly different SERPs depending on the point in time they search and query, especially for dynamic topics. Relying on static topics alone misses the document turnover and significant ranking changes. When only a static snapshot is considered, certain SERP components, such as AIOs or Top Stories, can be missed, depending on the age of the snapshot.
While for static topics AIOs appear to be an established SERP component, only about one third of the dynamic topics show one at any point in time, with a median appearance of four days after the topic emerged.
AIOs and the first result page rely on different documents. Furthermore, the overview citations change over time, both at the URL and domain levels.
The ranking is dynamic as well, and much more so for dynamic topics. It changes beyond replacing and reordering results. Even when the same web page is ranked again, it contains changes.

These findings highlight the necessity to capture search scenarios over time. The toolkit supports investigating the trajectories and changes of the individual SERP components, enabling much deeper analysis. This example shows the potential, yet the findings remain limited to the described topic sets, which differ in scope and character.

Our investigations show the potential of a longitudinal web data set, but they also highlight the limitations of current web sciences: Releasing a data set to the general public is not as straightforward as one might think. In our case, two legal issues block a fully archived and openly available version of our web crawl: (1) Section 60d of the German Copyright Act (UrhG) does not allow redistribution of the crawl to the general public in the form of an open access dataset. We may share the data with a clearly defined group for collaborative scientific research or to verify the quality of scientific research, but access must end once the research is complete. Something we cannot guarantee. (2) The data might contain person-related information that conflicts with the European General Data Protection Regulation (GDPR). Redistributions might include this personal information, as we cannot manually check a large-scale dataset and automatic methods might be flawed.

Because of these legal issues, longitudinal and open web research requires an open infrastructure resource. With \texttt{SnapIR}, we allow the crawling of datasets from web sources, a practice also supported and covered by the European AI Act, and we enable new opportunities for web studies. We see \texttt{SnapIR} as a central, open-science resource that enables and encourages independent small- to mid-size web research projects in academic environments.

\section{Conclusion}\label{sec:conclusion}

In this work, we present \texttt{SnapIR}, a novel Python toolkit to foster open web-centered information retrieval research. To semi-automatically create web collections, \texttt{SnapIR} covers the full pipeline from acquiring information
needs, over topic and query generation, gathering search engine result pages and
web page snapshots, up to relevance assessments through humans or LLMs. 
In a longitudinal analysis, we created a dataset over seven weeks in 2026 containing static and dynamic information needs. These preliminary results provide initial insight into how search scenarios of different topic types evolve over time.
%
\texttt{SnapIR} supports information retrieval research in dynamic domains, widening the scope from abstractive search scenarios to the increasingly important temporally contextualized settings.
Future work, enabled by the toolkit, should conduct deeper analysis of the evolving components, including, for example, the volatility and drift of the AIOs, sources, and rankings, how they might be influenced by content features of the web pages, and how relevance evolves over time.

\bibliographystyle{splncs04}
\bibliography{bib}
\end{document}